\documentclass[letterpaper,10pt]{article} 

\usepackage{opticameet3} 
\usepackage{subcaption}
\usepackage{booktabs}
\newcommand\authormark[1]{\textsuperscript{#1}}

\usepackage{amsmath,amssymb}
\usepackage[colorlinks=true,bookmarks=false,citecolor=blue,urlcolor=blue]{hyperref} 

\begin{document}

\title{An Open Event-Frame Dataset for Free-Space and Underwater Optical Communications}


\author{Da Huang, Yapeng Xie, Chengwei Fang, Akram Al-Hourani and Ke Wang}

\begin{abstract}
We present a hybrid event–frame optical communication dataset comprising 50 on-off-keying (OOK) recordings spanning nine bit rates, free-space and underwater channels, and varied distances and ambient lighting conditions, supporting event-based communication benchmarking.
\end{abstract}

\section{Introduction}
Unlike conventional frame-based cameras, event cameras asynchronously detect pixel-level brightness changes with microsecond-level temporal resolution, offering low latency and sparse data acquisition. These characteristics make them promising receivers for optical wireless communication (OWC), particularly for capturing rapidly varying optical signals without being constrained by conventional camera frame rates. Previous studies have demonstrated the potential of event cameras for optical signal decoding~\cite{wang2022}, vehicular visible-light communication~\cite{soga2025}, and underwater integrated sensing and communication (ISAC)~\cite{fang2026}. 
However, underwater optical signals are subject to absorption and scattering, making reliable signal detection and recovery challenging. While event cameras can detect rapid changes in optical intensity, they produce little information when there is no obvious motion in view. Therefore, conventional frame cameras may be favored to provide frame-wise supplementary spatial context that assists transmitter localization and event selection. 

Existing event-camera optical datasets, such as E-VLC~\cite{shiba2025}, DSEC~\cite{gehrig2021}, and EVIMO2~\cite{burner2022}, primarily provide event data (and synchronized frame recordings for some sets) for open-air localization and optical flow applications, rather than from an OWC perspective. To address this gap, we present a hybrid event-frame-based OOK dataset collected in both open-air and underwater conditions, covering multiple bit rates and distances. Targeting OWC in particular, the dataset provides event data along with synchronized frame streams, enabling investigations of event camera's responsivity and event-based bit recovery with the assistance of synchronized frame information. To our best knowledge, it is also the first underwater event-based dataset for OWC applications.

\section{Data Acquisition Setup}
\begin{figure}[h]
  \centering
  \begin{subfigure}{0.49\linewidth}
      \centering
      \includegraphics[width=\textwidth]{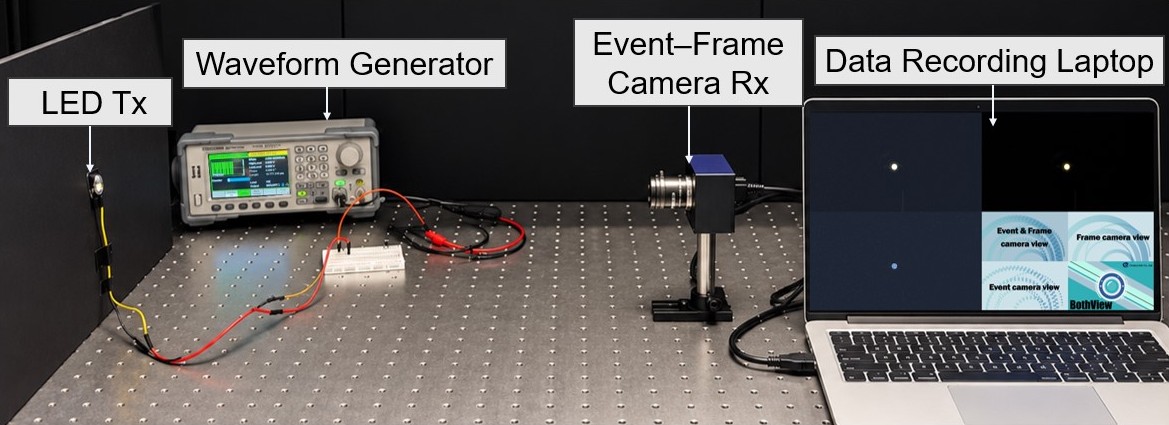}
        \caption{Setup for FSO data acquisition.}
        \label{fig:FSO}
  \end{subfigure}
  \begin{subfigure}{0.49\linewidth}
      \centering
      \includegraphics[width=\textwidth]{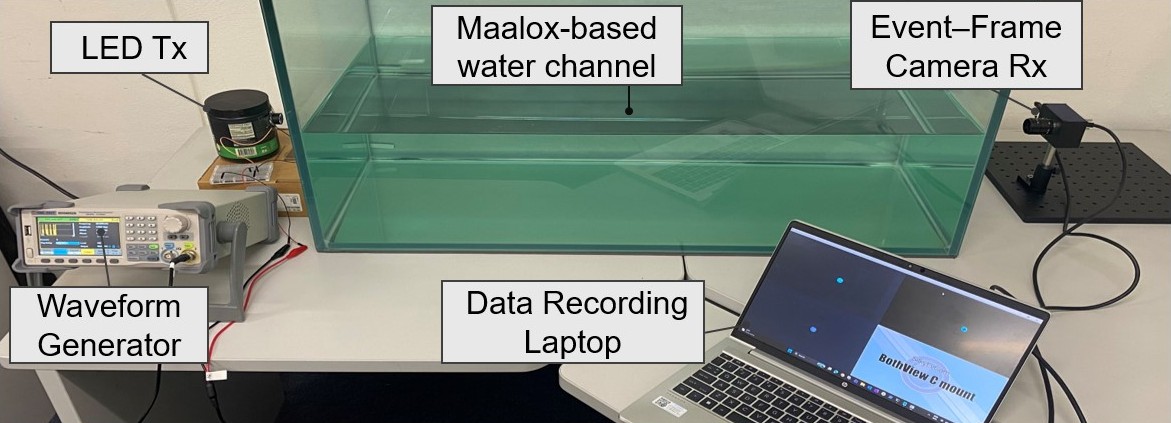}
        \caption{Setup for underwater data acquisition.}
        \label{fig:underwater}
  \end{subfigure}
  \caption{Experimental data collection setup for different channel conditions.}
\end{figure}

As shown in Fig.~\ref{fig:FSO}, the data collection setup contains the following components:
\begin{itemize}
    \item \textbf{Signal generator:} A Siglent SDG6052X waveform generator outputs modulated OOK signals as voltage. With an offset of $V_\text{offset}=2.5$~V and a peak-to-peak amplitude of $V_\text{pp}=5$~V, an output of 0~V denotes a 0 bit, while an output of 5~V denotes a 1 bit.
    \item \textbf{Transmitter:} The waveform generator drives the LED through a series current-limiting resistor. A warm-white LED (SJ-3W-WW, iPixelLED) is used for free-space optical (FSO) transmission, with a measured received optical power of 0.42 $\mu$W and 0.139 $\mu$W at distances of 0.5 m and 1 m, respectively. For underwater transmission, a high-brightness blue LED (SP-12, SinkPAD-II) is employed, with 0.19 $\mu$W of received optical power measured at 1 m.
    \item \textbf{Receiver:} A SilkyEvCam BothView C-mount hybrid camera is used to receive the optical signal. It includes a built-in frame camera and event camera, synchronized to record image frames and events simultaneously. The camera is equipped with a 12~mm prime lens, with the aperture set to f/8 for all data collection. The frame camera runs at $\sim$59.77~fps, and the event camera has 1~$\mu$s resolution. At the start of each frame, the frame camera generates a sync pulse that the event camera records as an external trigger, helping align both sources during post-processing.
\end{itemize}

For the FSO channel, the data were collected with the LED and the camera either 0.5~m or 1~m apart. For the Maalox-based underwater channel with an attenuation coefficient of approximately 0.406 m$^{-1}$, as depicted in Fig.~\ref{fig:underwater}, a fixed distance of 1~m is used. For both conditions, data are collected with the room lights on or off.

\section{Signal Structure}
All transmitted bits are taken from four standard maximal-length pseudorandom binary sequences (PRBSs). Once generated, the same PRBS patterns are used throughout the data collection. To achieve different bit rates, all the PRBS sequences are upsampled with 16 samples per symbol (SPS) and transmitted at various sample rates. The detailed setup combinations are listed in Table~\ref{tab:rates}. In summary, data at nine bit rates were collected, where different PRBS sequences are used for different bit rates to obtain a reasonable block length. During transmission, the identical PRBS block is replayed multiple times with a one-second gap (at 0~V) in between and a one-second 0~V tail at the end, so that most records last about 22--27~s. Note that the 100~kbps and 200~kbps sequences are exploratory signals used to test the event camera's upper limit on temporal resolution; therefore, they are transmitted without repetition, and only over the FSO channel.

\begin{table}[htbp]
\centering
\caption{Bit rates, lengths and patterns of the transmitted signals.}
\label{tab:rates}
\footnotesize
\begin{tabular}{lllrlrrl}
\hline
Bit rate & $F_s$ & PRBS & Bits/block & Block & Repeats & Record \\
\hline
10 bps & 160 Sa/s & PRBS7 & 127 & 12.70 s & 2 & 27.40 s  \\
20 bps & 320 Sa/s & PRBS7 & 127 & 6.35 s & 3 & 22.05 s \\
200 bps & 3.2 kSa/s & PRBS9 & 511 & 2.555 s & 7 & 24.885 s  \\
500 bps & 8 kSa/s & PRBS9 & 511 & 1.022 s & 13 & 26.286 s  \\
1 kbps & 16 kSa/s & PRBS9 & 511 & 0.511 s & 18 & 27.198 s  \\
10 kbps & 160 kSa/s & PRBS11 & 2047 & 0.2047 s & 21 & 25.299 s  \\
20 kbps & 320 kSa/s & PRBS11 & 2047 & 0.102 s & 23 & 25.354 s  \\
100 kbps & 1.6 MSa/s & PRBS20 & 1048575 & 10.486 s & 1 & 10.486 s  \\
200 kbps & 3.2 MSa/s & PRBS20 & 1048575 & 5.243 s & 1 & 5.243 s  \\
\hline
\end{tabular}
\end{table}

\section{Dataset Structure}
The dataset is available at \url{https://doi.org/10.5281/zenodo.23449563} ~\cite{dataset}. The dataset involves no living subjects, so no ethical concerns apply to its use. A detailed explanation of the dataset is also available in the README file at the provided link. Apart from the collected data and README instructions, the dataset also provides all the generated PRBS bit sequences as $*.mat$ file, which can be used as ground truth, and two helper reader functions that load event data using MATLAB or Python.

The dataset is structured into multiple subfolders, with each subfolder containing the files belonging to a specific combination of bit rate, distance, light condition, and channel condition. In total, 50 sets of data are collected, with a total size of around 14.5~GB. The following files can be found in each folder: a) a \textit{*.mp4} file containing the output of the frame camera, b) a \textit{*\_cd.bin} file that stores the events recorded by the event camera and a \textit{*\_trigger.bin} file that stores the frame-start sync pulses generated by the frame camera, and c) a \textit{*\_result.txt} log that reports the numbers of recorded triggers, captured frames and lost frames, and, only for recordings in which frames were lost, a \textit{*\_lost-cam-frame.txt} file that lists the lost frames. The two \textit{*.bin} files contain the actual event data recorded by the event camera in a tabular format. Each data entry in the corresponding \textit{*.bin} file follows the structure outlined in Table~\ref{tab:records}. In \textit{*\_cd.bin}, each entry represents an event $p$ that happened at the given timestamp $t$ and position $(x,y)$, while the entries in \textit{*\_trigger.bin} record the trigger edges that happened at the given timestamps. In this dataset, $p=1$ indicates an ON event (the pixel becomes brighter) or a rising trigger edge (i.e., the start of a new frame); $p=0$, on the other hand, indicates an OFF event (the pixel becomes darker) or the falling edge of trigger signals.
\begin{table}[htbp]
\centering
\caption{Structure of the event camera's \texttt{*.bin} files.}
\label{tab:records}
\footnotesize
\begin{subtable}[t]{0.49\textwidth}
\centering
\caption{CD record, \texttt{\_cd.bin} (13 bytes)}
\label{tab:records-cd}
\begin{tabular}{rlll}
\hline
Type & Field & Description \\
\hline
uint16 & $x$ & column pixel \\
uint16 & $y$ & row pixel \\
uint8  & $p$ & event, 1 = ON (brighter), 0 = OFF (darker) \\
int64  & $t$ & timestamp [$\mu$s] \\
\hline
\end{tabular}
\end{subtable}\hfill
\begin{subtable}[t]{0.49\textwidth}
\centering
\caption{Trigger record, \texttt{\_trigger.bin} (10 bytes)}
\label{tab:records-trigger}
\begin{tabular}{rlll}
\hline
Type & Field & Description \\
\hline
uint8 & $p$  & trigger event, 1 = rising edge, 0 = falling edge \\
uint8 & id   & trigger channel \\
int64 & $t$  & timestamp [$\mu$s] \\
\hline
\end{tabular}
\end{subtable}
\end{table}

As a quick check, Table~\ref{tab:events_per_segment} presents the average event counts per PRBS block for a few bit rates to verify the stability of event data acquisition. The standard deviations are no more than 4\% of the measured means.
\begin{table}
  \centering
  \footnotesize
  \caption{Average events detected per PRBS block (mean $\pm$ std, $\times 10^{3}$ events).}
  \label{tab:events_per_segment}
  \begin{tabular}{llcccccc}
    \toprule
    Bit rate & FSO\_On\_0.5m & FSO\_Off\_0.5m & FSO\_On\_1m & FSO\_Off\_1m & Underwater\_On\_1m & Underwater\_Off\_1m \\
    \midrule
    20\,bps   & $1948 \pm 2.2$  & $3936 \pm 73.9$ & $584 \pm 2.3$ & $1173 \pm 21.0$ & $4793 \pm 7.1$  & $6113 \pm 5.0$ \\
    500\,bps  & $1682 \pm 12.0$ & $2105 \pm 14.9$ & $473 \pm 2.7$ & $578 \pm 4.7$   & $5121 \pm 33.3$ & $5328 \pm 35.7$ \\
    10\,kbps & $533 \pm 16.3$  & $588 \pm 17.6$  & $146 \pm 4.4$ & $170 \pm 4.3$   & $1619 \pm 53.3$ & $1617 \pm 55.4$ \\
    \bottomrule
  \end{tabular}
\end{table}

\section{Potential Applications}
\begin{figure}[htbp]
\centering
\includegraphics[width=0.9\textwidth]{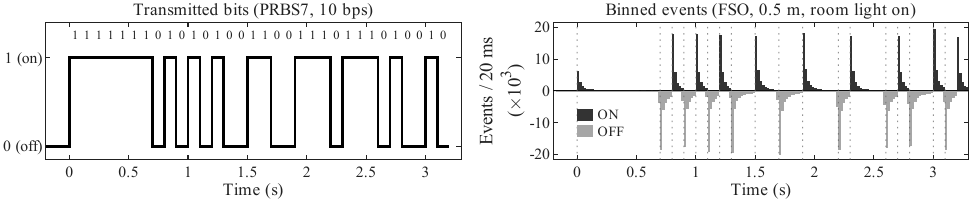}
\caption{An example of binned event counts (right) that correspond to the transmitted bit sequence (left).}
\label{fig:bits_events}
\end{figure}

The dataset can be used to study the event camera's characteristics and responsiveness with respect to the transmitted reference signals. Fig.~\ref{fig:bits_events} gives a simple example. 
In addition, the dataset can serve as a benchmark for testing event-based signal processing algorithms. For instance, the dataset can be used to test event-based bit recovery and timing alignment under varying conditions. Alternatively, the hybrid frame-event data can be used jointly for subsequent signal processing such as smart region-of-interest selection and event filtering.

\end{document}